\documentclass[11pt,a4paper]{article}
\usepackage[T1]{fontenc}
\usepackage[utf8]{inputenc}
\usepackage{lmodern}
\usepackage{textcomp}
\usepackage[margin=2.5cm]{geometry}
\usepackage{amsmath,amssymb}
\usepackage{graphicx}
\usepackage{longtable,booktabs,array,calc}
\usepackage{caption}
\usepackage{pdflscape}
\usepackage[hidelinks]{hyperref}
\usepackage{xurl}
\usepackage{newunicodechar}
\usepackage{authblk}
\newunicodechar{α}{\ensuremath{\alpha}}
\newunicodechar{β}{\ensuremath{\beta}}
\newunicodechar{γ}{\ensuremath{\gamma}}
\newunicodechar{π}{\ensuremath{\pi}}
\newunicodechar{ρ}{\ensuremath{\rho}}
\newunicodechar{τ}{\ensuremath{\tau}}
\newunicodechar{ᵢ}{\ensuremath{_i}}
\newunicodechar{₀}{\ensuremath{_0}}
\newunicodechar{₂}{\ensuremath{_2}}
\newunicodechar{²}{\ensuremath{^2}}
\newunicodechar{¹}{\ensuremath{^1}}
\newunicodechar{⁴}{\ensuremath{^4}}
\newunicodechar{⁻}{\ensuremath{^{-}}}
\newunicodechar{−}{\ensuremath{-}}
\newunicodechar{×}{\ensuremath{\times}}
\newunicodechar{≤}{\ensuremath{\leq}}
\newunicodechar{≥}{\ensuremath{\geq}}
\providecommand{\tightlist}{\setlength{\itemsep}{0pt}\setlength{\parskip}{0pt}}
\title{Do dive planners keep their own gradient factors? An audit
of four open-source decompression codes with Lean-proved
endpoint theorems}
\author[1,2]{Hiroki Fukui\thanks{Corresponding author: fukui@somec.org; ORCID 0009-0008-7122-522X}}
\affil[1]{Research Institute of Criminal Psychiatry / Sex Offender Medical Center, Tokyo, Japan}
\affil[2]{Department of Neuropsychiatry, Kyoto University, Kyoto, Japan}
\date{}

\begin{document}
\maketitle
\begin{abstract}
\textbf{Background and Objective:} Planners implementing the
Bühlmann ZHL-16C model with gradient factors (GF) are rarely
tested against their own settings, and no standard says how.
We asked whether open-source planners keep their configured
GF line and, where not, which code is responsible.

\textbf{Methods:} We proved in Lean 4 when endpoint ceiling
checks certify a whole constant-rate ascent, and built an
interval-arithmetic scorer on these theorems. Four planners
(dive-deco, OSTC4, hwOS, Subsurface), built at pinned
commits, each planned 720 air profiles (18--60 m, 10--60
min, six GF pairs); the schedule shown to the diver was
scored against the planner's own GF line and constants.
Observation builds logged internal state; comparison builds
made one change each. Violations were sized as extra stop
time and ceiling distance; certified GF was compared with
decompression sickness (DCS) in published US and Swedish
naval trials.

\textbf{Results:} dive-deco violated 372 of 720 schedules
(required GF up to 0.101 above the line; schedules up to
2.30 m shallower than the ceiling); recomputing all
compartments removed every violation. Subsurface violated 64
at surfacing through a 1-mbar rounding, removed by an
unrounded final check. hwOS's own state left its line in 178
of 719 plans and none after an exact ceiling round-up; its
displayed schedules violated in 90, then 57. In OSTC4, four
10-s exposure-table entries are mistyped; with tissues
updated every second as in the firmware, 283 of 720
schedules violated on reference coefficients and 2 after
correcting them; on OSTC4's own constants 407 and 225 did on
the rebuilt stop tables, but only 15 of 605 along the ascent
the corrected planner adopted. Extending existing stops
repaired most violating schedules (median 5--103 s per
planner); 62 dive-deco schedules violated before or at their
first stop. In a US Navy trial pair with equal stop time,
the deep-stop schedule had the lower certified GF (the least
constant GF it complies with; 0.762 against 0.943) and more
DCS (10/198 against 3/192).

\textbf{Conclusions:} The largest violation of each planner
ranged from 4 mm to 2.30 m. A single code change removed
those of dive-deco and Subsurface, all but two of OSTC4's on
reference coefficients, and those in hwOS's own state. A
certified GF measures compliance with a model, not DCS risk.

\end{abstract}

\hypertarget{introduction}{%
\section{Introduction}\label{introduction}}

Most recreational and technical divers delegate
decompression to a dive computer or a planning program.
Their safety record rests mainly on operational experience
rather than validation against human outcomes \cite{r1,r2}.
The European standard for depth gauges, EN 13319, excludes
decompression information from its scope \cite{r3}, and we
know of no standard that specifies the decompression
calculation. Comparative studies have found total
decompression times for the same profile varying by up to a
factor of two between computers, as summarised by Fraedrich
\cite{r4}.

Many products state that they implement the Bühlmann ZHL-16C
model \cite{r5,r6} with Baker's gradient factors \cite{r7}: a
pair (GF\_low, GF\_high) defines a line from GF\_low at an
anchor depth to GF\_high at the surface, and the diver may
not rise above the ceiling that this line allows. The family
name leaves open the coefficient table, the water-vapour
pressure, the initial tissue state, how the anchor is set,
where the GF is evaluated, and how the ceiling is checked
between stops. A user who sets 30/70 has no way to know
whether the schedule shown keeps 30/70 under the program's
own choices.

\textbf{Prior work.} Fraedrich \cite{r4} compared four
commercial algorithms with US Navy human trials. Sayer et
al.~\cite{r8} compressed 43 computer models to five simulated
depths and found their no-stop times more conservative than
standard tables shallower than 30 msw and less conservative
deeper. Cialoni et al.~\cite{r9} computed the maximum GF
reached in recorded dives; De Ridder et al.~\cite{r10} found
that lower GF settings give deeper first stops and more
supersaturation of slower compartments, so that more
conservative settings are not necessarily safer. Bajaj et
al.~\cite{r11} verified a diving controller, and Marsh
\cite{r12} analyses decompression schedules geometrically. We
found no study that runs real decompression code against its
own configured GF line with certified verdicts and traces
each failure to a line of code.

This paper asks that question for four open-source planners.
Each is built at a pinned commit, with only the host
adaptations and read-only accessors documented in S4, run on
a fixed grid of profiles, and scored against its own GF line
and constants with a scorer whose decisive steps are proved
in Lean. Where a schedule fails, we observe the planner's
internal state and make one change to test the cause. We
contribute:

\begin{enumerate}
\def\labelenumi{\arabic{enumi}.}
\tightlist
\item
  \textbf{A certified scorer.} Endpoint theorems that say
  when checks at the ends of constant-rate segments certify
  the whole ascent, a scorer built on them, and a
  conformance test any planner can run.
\item
  \textbf{An audit with causes.} Violations in all four
  planners; in dive-deco and Subsurface a single code change
  removed them, in hwOS it removed them from the planner's
  own state, in OSTC4 correcting a table defect removed all
  but two on reference coefficients, and a first-stop
  mechanism was observed inside the planner.
\item
  \textbf{Size and meaning.} The extra stop time and ceiling
  distance each violation implies, and a human-trial pair in
  which the schedule with the lower certified GF had more
  DCS, consistent with compliance with a model not measuring
  DCS risk.
\end{enumerate}

\hypertarget{methods}{%
\section{Methods}\label{methods}}

\hypertarget{model-and-reference-protocol}{%
\subsection{Model and reference
protocol}\label{model-and-reference-protocol}}

For compartment \emph{i} with half-time τᵢ, tissue inert-gas
pressure \emph{P} follows dP/dt = kᵢ(π − P), kᵢ = ln 2/τᵢ,
where π is the inspired inert-gas pressure; for a
constant-rate change of ambient pressure the solution is the
Schreiner equation \cite{r13}. With Bühlmann coefficients
\emph{a}, \emph{b} and c = 1/b − 1, the \textbf{required GF}
of a compartment at ambient pressure \emph{A} is ρ = (P −
A)/(a + cA). A schedule complies at gradient factor \emph{g}
if ρ ≤ g for every compartment at every instant; for a pair
(L, H) with anchor depth d\_a, g = (1 − u)L + uH with u = 0
at and below the anchor (and during descent and bottom time)
and u rising linearly in depth to 1 at the surface; the GF
is evaluated at the current depth. This continuous line,
reconstructed from each planner's settings and the anchor it
reports, is what we call the planner's own GF line; where no
positive anchor is reported, the deepest stop is used, and
with no stop the line is GF\_high throughout. dive-deco
evaluates its GF at the current depth, truncated to a whole
percent; OSTC4, in its stop loop, at the depth of the next
stop; hwOS at the current depth in whole metres (Table 1).
For hwOS and Subsurface the verdicts are also checked
against the planner's own internal state, and for OSTC4
against the ascent it adopted (Sections 3.3--3.5).

\textbf{Reference protocol.} ZHL-16C nitrogen coefficients
with compartment 1b (5 min) \cite{r5,r6}, inert fraction 0.79,
water-vapour pressure 0.0627 bar, surface pressure 1.0 bar,
10 m = 1 bar, tissues at surface equilibrium before the
dive. The audit scores each planner against its own
constants where they differ (Section 2.3), and every scored
row records the condition used.

\hypertarget{endpoint-theorems-and-the-certified-scorer}{%
\subsection{Endpoint theorems and the certified
scorer}\label{endpoint-theorems-and-the-certified-scorer}}

We proved in Lean 4 \cite{r14} with Mathlib \cite{r15} (110
audited declarations in 16 files, using only the standard
axioms propext, Classical.choice and Quot.sound) when
compliance at the two ends of a constant-rate ascent on a
fixed gas implies compliance throughout.

\begin{itemize}
\tightlist
\item
  \textbf{Fixed GF.} The ceiling excess of each compartment,
  tolerated ambient pressure minus ambient pressure, has the
  form α + βt + γe\textsuperscript{−kt} with β ≥ 0; if it is
  non-positive at both ends of a segment it is non-positive
  throughout, for any initial tissue state
  (\texttt{physical\_segment\_safe}). The \textbf{certified
  GF} of a schedule, the least constant GF it complies with,
  is therefore the maximum of zero and of ρ over segment
  endpoints and compartments, and the schedule complies at
  that value (\texttt{certGF\_eq\_planRho},
  \texttt{planSafe\_certGF}). Descents with tissue at or
  below ambient pressure add nothing
  (\texttt{rise\_safe\_anyGF}).
\item
  \textbf{Interpolated GF.} With 0 ≤ GF\_low ≤ GF\_high and
  GF linear along the segment, endpoint checks suffice when
  2cv ≥ k(a + cA₀), where \emph{v} is the rate of fall of
  ambient pressure and A₀ the starting ambient pressure
  (\texttt{linear\_gf\_endpoint\_safe}); for the 1b table
  this holds at 9 m/min or faster from any depth up to 90 m.
  For a fixed anchor, a plan whose GF-varying segments meet
  this condition complies at (L, H) at every instant if and
  only if it complies at every segment endpoint, the anchor
  crossing included (\texttt{wplanSafe\_iff\_wplanEnd}). The
  condition cannot be dropped: a certified counterexample
  complies at both ends and violates inside.
\end{itemize}

The scorer splits each schedule at the anchor, propagates
the sixteen tissue states exactly, and evaluates every
endpoint in 40-digit interval arithmetic \cite{r16} (mpmath
\cite{r17}) with outward rounding. Verdicts are \emph{comply},
\emph{violate} or \emph{undetermined}; where a GF-varying
piece fails the rate condition, the interior is checked
rigorously. The theorems are proved in Lean; the scorer that
applies them is Python code, tested against 59 regression
cases rather than proved (S3). A \emph{violate} verdict is
certain for the path scored. In the audit every
\emph{comply} verdict was reached at segment endpoints with
the rate condition met; no piece needed the interior check.

\hypertarget{planners-grid-and-drivers}{%
\subsection{Planners, grid and
drivers}\label{planners-grid-and-drivers}}

We selected four open-source implementations of ZHL-16C with
gradient factors, one each from a library, two dive-computer
firmwares and a dive-log program, at pinned commits (Table
1): dive-deco 6.1.2, a Rust library (commit 7f70ce0)
\cite{r18}; the OSTC4 dive-computer firmware (28d8ed2) and the
hwOS firmware of the OSTC 2/3/plus series (794b0dc), both
from heinrichs weikamp, taken from GitHub mirrors of the
official repositories \cite{r19,r20}; and the planner of the
Subsurface dive log (22804ae) \cite{r21}. On the audit date
the official repositories held the same OSTC4
\texttt{decom.c} byte for byte and the same hwOS
\texttt{p2\_deco.c} code, and a host build of the official
hwOS file produced the same 720 schedules.

Each planner was built on a host computer and driven as its
own program uses it: dive-deco through its library
interface; OSTC4 through \texttt{buehlmann\_calc\_deco},
with tissues updated and the planner called every second
during the bottom, as the firmware updates tissues once a
second in dive mode; the hwOS engine invoked twice per
second as in dive mode, with plans restarted on completion;
and Subsurface's unmodified \texttt{plan()} with stubs for
its user interface. A driver prints, for every profile, the
schedule the diver is shown and the anchor depth the planner
uses. We score that schedule followed at the configured
ascent rate; where the planner's own path or state differs,
it is scored or observed as well. The grid comprises air
dives to 18--60 m in 3 m steps, bottom times of 10--60 min
(from leaving the surface), and GF pairs 30/70, 40/85,
50/80, 20/85, 35/75 and 100/100: 720 profiles, descent 18
m/min, ascent 10 m/min, last stop 3 m. Each profile is an
independent dive.

\textbf{Own constants.} dive-deco and hwOS use a 4-min first
compartment (a 1.2599, b 0.5050); OSTC4 uses water-vapour
pressure 0.0493 bar and an initial nitrogen fraction of
0.7902; hwOS 0.7902; Subsurface 0.781 (inspired 0.79 in
all). hwOS works in metres of 0.09807 bar, which we convert.
Each schedule is scored with the planner's own coefficients,
initial state and anchor; OSTC4's stop table is also scored
on the common reference coefficients.

\hypertarget{observation-and-comparison-builds}{%
\subsection{Observation and comparison
builds}\label{observation-and-comparison-builds}}

An \textbf{observation build} adds logging only; for OSTC4
and hwOS the schedules must be byte-identical to those of
the plain build. We logged the ascent the OSTC4 planner
adopted and its ceiling before and after its first-stop
decision, the margin of hwOS's own sixteen simulated tissues
with its own coefficients and GF rule at every plan event
(on arrival at a depth and at the end of each exposure), and
the surface GF of the tissue state that Subsurface's
\texttt{plan()} returns.

A \textbf{comparison build} makes one change to test a cause
on the fixed grid; it is not a proposed fix. The changes
were: in dive-deco, applying the sloped GF to every
compartment in planning mode; in OSTC4, setting four entries
of the 10-s exposure tables to the values of the tables' own
formula; in hwOS, an exact round-up in the two conversions
of the ceiling to whole metres; in Subsurface, comparing the
unrounded tolerated pressure with surface pressure on the
last step to the surface, and, separately, starting the
tissues at 0.790.

\hypertarget{size-of-a-violation}{%
\subsection{Size of a violation}\label{size-of-a-violation}}

For each violating schedule, the \textbf{evidence point} is
the segment endpoint (or certified interior point) with the
least margin. We report two ceiling distances there, with
the tissue state fixed: with the GF frozen at its value at
that point, and with the GF following the GF line as a
function of depth. \textbf{Extra stop time} is found
greedily: walking the existing stops in order, each is
extended by a whole number of seconds found by bisection
over 0--3600 s after which every endpoint up to the end of
the next stop complies, and the whole extended schedule must
then pass the full compliance check. Only schedules that
pass are counted as repaired; the result is an achievable
total for this procedure, an upper bound on the least total
at the existing stop depths. A violation before or on
arrival at the first stop cannot be repaired by extending
existing stops and is counted separately.

\hypertarget{conformance-test}{%
\subsection{Conformance test}\label{conformance-test}}

The scorer is packaged as a test that a planner's developers
can run in continuous integration. A driver prints schedules
in a fixed format with the planner's anchor and, optionally,
a completion status (an omitted status counts as complete);
a configuration file gives the planner's constants. The test
checks the format and the coverage of the expected profile
set before scoring, rejects any reported incompleteness, and
exits with 0 only when every expected profile is present
once, readable and compliant; a certain violation gives 1
and any other failure (missing, duplicate or unreadable
rows, planner errors or warnings, undetermined verdicts)
gives 2.

\hypertarget{human-outcomes}{%
\subsection{Human outcomes}\label{human-outcomes}}

We computed the certified GF of air schedules tested in US
and Swedish naval trials with reported DCS outcomes: the
paired shallow-stop and deep-stop schedules of NEDU TR 11-06
(170 fsw, 30 min bottom time, 174 min total stop time in
both) \cite{r22}, the VVal-79 schedule tested by Andrew and
Doolette (132 fsw, 20 min) \cite{r23}, and the two schedules
of a trial at the Swedish Armed Forces Diving and Naval
Medicine Center reported there \cite{r23}. Schedules were
standardised: surface equilibrium, the reported target
travel rates (60/30 fsw/min where none was reported), not
the rates measured in individual dives, 33 fsw = 1 atm. This
is a retrospective secondary analysis whose comparisons were
fixed after the outcomes and certified GFs had been seen;
its main finding is the within-trial NEDU pair. Published
no-stop times of closed-source computers were converted in
the same way into the set of constant GFs that reproduce
them (S6).

\hypertarget{use-of-ai-tools-in-the-research}{%
\subsection{Use of AI tools in the
research}\label{use-of-ai-tools-in-the-research}}

Large language models assisted with code, proofs and
analyses under the author's direction (Claude, Anthropic;
ChatGPT, OpenAI, for independent review). Points raised in
review were reproduced and re-implemented before use, and
all theorems were checked by Lean.

\hypertarget{results}{%
\section{Results}\label{results}}

\hypertarget{overview}{%
\subsection{Overview}\label{overview}}

Table 2 lists the violations of each planner against its own
GF line, with the path scored and the denominator. All four
planners produced schedules that leave their GF line; all
violations are certain under interval arithmetic. In
dive-deco the violations sit at the anchor and the first
stops; in OSTC4 most often at the 3--9 m stops; in hwOS and
Subsurface, as displayed, at surfacing.

\hypertarget{dive-deco-the-planner-recomputes-only-the-leading-compartment}{%
\subsection{dive-deco: the planner recomputes only the
leading
compartment}\label{dive-deco-the-planner-recomputes-only-the-leading-compartment}}

In planning mode, dive-deco applies the sloped GF only to
the leading compartment, chosen from M-values at GF\_high. A
compartment that would lead under GF\_low is missed. With
its own coefficients and anchor, 24 of 720 schedules
violated when the bottom was logged once and 372 when it was
logged every second (worst margin −0.101). Removing the
planning-mode exception gave 0 violations in both
conditions.

The anchor depends on the logging granularity: dive-deco
fixes it the first time the ceiling becomes positive and
never resets it. With one-second logging the anchor changed
in 533 of 720 profiles (median 6.9 m against 17.2 m with a
single record) and the schedule in 476. After the change
both logging conditions comply, so the anchor rule does not
by itself break the GF line; it makes the line depend on how
the dive was recorded. dive-deco's 4-min first compartment
explains the remaining 34 violations seen when the corrected
schedules are scored with the 1b table.

\hypertarget{ostc4-four-mistyped-coefficients-and-a-rolled-back-first-stop}{%
\subsection{OSTC4: four mistyped coefficients and a
rolled-back first
stop}\label{ostc4-four-mistyped-coefficients-and-a-rolled-back-first-stop}}

Of 352 precomputed exposure coefficients (22 tables × 16
compartments) in \texttt{decom.c}, four in the 10-s tables
differ from 1 − 2\^{}(−10 s/τ) for the file's own half-times
by more than 10⁻⁴ (relative errors +9.98\% and −11.63\% for
nitrogen compartments 5 and 14, +11.20\% and −6.38\% for
helium); after correction all 352 decimal literals agree
within 3×10⁻¹². The firmware updates tissues every second,
which uses the 1-s table; the planner uses the 10-s table
for the time spent at stops. With tissues updated and the
planner called every second during the bottom, 283 of 720
stop tables, followed at 10 m/min, violated on the common
reference coefficients (worst margin −0.032) and 2 after the
correction, which lengthened total stop time in 332
schedules; on OSTC4's own constants, 407 and 225. Calling
the planner once at the end of the bottom gave the same
counts, and with the table corrected the same schedule in
all 720 profiles. Of the 225, 204 violate on arrival at a
stop above the first, and 208 comply along the ascent the
planner itself adopted, which takes 9.5 m/min over part of
the way. Updating tissues in 10-s steps during the bottom,
which the firmware does not do, brings the defective entries
into bottom uptake as well; then the counts were 2 and 2 on
the common coefficients and 182 and 225 on OSTC4's own.
Separately, the planner keeps the anchor of its previous
plan in a global variable; our harness resets it for each
dive; without the reset, 7 rows of the corrected build
called once change with the order of the profiles.

On the 605 profiles with a continuous adopted ascent after
correction, 220 violated when the displayed stop table was
followed at 10 m/min and 15 along the planner's adopted
ascent; 12 violated on both. Along the adopted ascent (605
continuous paths), 4 schedules violated with the reference
water-vapour pressure replaced by OSTC4's 0.0493 bar, and 15
with OSTC4's initial state as well; 13 of these are within
−0.002. The two larger ones coincide with how the first stop
is chosen, observed inside the planner. The planner ascends
in 3 m trials; when the required stop lies deeper than the
trial position, it restores the tissues but retains the stop
computed in the trial state, and it ascends to that stop
without checking the ceiling on arrival. The ceiling was
8.994 m after the trial and 9.235 m on arrival at the 9 m
stop (30 m/25 min, 40/85), and 2.967 m and 3.123 m at the 3
m stop (45 m/15 min, 100/100).

\hypertarget{hwos-a-lenient-round-up-at-surfacing}{%
\subsection{hwOS: a lenient round-up at
surfacing}\label{hwos-a-lenient-round-up-at-surfacing}}

hwOS converts the ceiling to whole metres as
\texttt{(unsigned\ char)(ceiling\ *\ BAR\_TO\_METER\ +\ 0.99)}
in its stop search and its surfacing check
(\texttt{p2\_deco.c}, lines 1416 and 1548), so a ceiling
below about 1 cm counts as 0 m. Observed at every plan event
with its own tissues, coefficients and GF rule, the planner
left its GF line in 178 of 719 complete schedules (worst
−0.0028); in 98 of them only at the moment of arrival at a
shallower depth, before the next exposure. With an exact
round-up at the two places and nothing else changed, none
remained (least margin +0.0000097). Scoring the planner's
internal path, with a continuous descent prepended, gave 179
and 0.

The schedule hwOS displays differs from its internal path.
Between stops the planner tries the next stop without
advancing time and moves up if it passes; the displayed
schedule then ascends at 10 m/min (hwOS metres). The two
paths gave different verdicts in 119 schedules, and
restoring the skipped time (6 s per metre) to the internal
path reduced the difference to 10. Scored as displayed, 90
of 719 schedules exceeded GF\_high at surfacing (worst
−0.0101); with the exact round-up, 57 (34 resolved, 56
remained, 1 new). One plan (60 m/60 min, 30/70) was cut
short: the counter of chained 99-minute stop entries is
reset only when the table is cleared, so after one chaining
at 6 m and one at 3 m, the third attempt at 3 m raised the
planner's incomplete-calculation warning and the schedule
ended unfinished.

\hypertarget{subsurface-the-last-millibar}{%
\subsection{Subsurface: the last
millibar}\label{subsurface-the-last-millibar}}

Subsurface's ceiling function rounds the tolerated pressure
difference to whole millibars
(\texttt{lrint(pressure\_delta\ ×\ 1000)},
\texttt{core/deco.cpp}), so on the last step to the surface
a ceiling below 0.5 mbar (about 5 mm) counts as zero. Scored
as samples of its final plan, 64 of 720 schedules exceeded
GF\_high at surfacing (worst margin −0.0012, ceiling
distance at most 4.1 mm); the tissue state that
\texttt{plan()} itself returned at the surface exceeded
GF\_high in 70 (64 in both, 6 only internally; largest
excess 0.0012). Comparing the unrounded tolerated pressure
with surface pressure on the last step only changed 70
schedules and removed every violation in both views.

Subsurface starts the tissues at a nitrogen fraction of
0.781 while the diver breathes 0.79. Scoring the unchanged
schedules from 0.79 instead gives 286 violations, a
sensitivity of the scorer; planning from 0.790 changes 493
schedules and gives 49 violations (56 internally).
Subsurface's ceiling interpolates the tolerated tissue
pressure linearly between the surface and the anchor. Per
compartment, the reference tolerated tissue pressure exceeds
this line by c(H − L)(P\_a − P\_s)u(1 − u) ≥ 0 inside the
interpolation interval (P\_a, P\_s the anchor and surface
pressures, u the position from the anchor), so this form is
conservative and agrees at both ends.

\hypertarget{size-of-the-violations}{%
\subsection{Size of the
violations}\label{size-of-the-violations}}

Table 3 gives the extra stop time and ceiling distance of
each violation. For dive-deco with one-second logging, 310
of 372 schedules were repaired by extending existing stops
(median 103 s, maximum 1698 s; at most 14\% of a schedule's
own stop time); 62 violated before or on arrival at their
first stop and cannot be repaired that way. The largest
ceiling distance was 2.30 m. Bringing OSTC4's violating
schedules into compliance (1-s updates, common coefficients)
took a median of 41 s and at most 80 s (281 of 283 repaired;
0.33 m with the GF frozen at the evidence point, 0.39 m with
the GF following its line; on OSTC4's own constants 396 of
407, median 58 s, at most 278 s, 0.43 m), hwOS at most 309 s
(median 57.5 s; 0.04 m) and Subsurface at most 41 s (median
5 s; 4 mm).

\hypertarget{compliance-is-not-risk}{%
\subsection{Compliance is not
risk}\label{compliance-is-not-risk}}

The two NEDU schedules share depth, bottom time and 174 min
of total stop time and differ in how the stop time is
distributed: the shallow-stop schedule is prescribed by the
gas-content VVAL18 Thalmann algorithm, the deep-stop
schedule is the BVM(3) bubble model's distribution of the
same time \cite{r22}. The DCS difference is that report's
finding; what is added here is each schedule's certified GF
and the compartment and moment that bind it. The deep-stop
schedule has the lower certified GF (0.762 against 0.943)
and had more DCS (10/198 after case review, initially
11/198, against 3/192). The binding points differ: for the
shallow-stop schedule, arrival at the first stop in
compartment 3; for the deep-stop schedule, surfacing in
compartment 9. The VVal-79 schedule (0/96 DCS) has certified
GF 0.996, and the two Swedish schedules 1.057 and 0.954 (2
treated cases in 29 dives after excluding 3 dives censored
by oxygen breathing, whose schedule was not reported)
\cite{r23}. A certified GF says how far a schedule stays
inside a model's ceiling, not how likely it is to cause DCS.

\hypertarget{discussion}{%
\section{Discussion}\label{discussion}}

\hypertarget{what-the-audit-shows}{%
\subsection{What the audit
shows}\label{what-the-audit-shows}}

All four planners leave the GF line they are configured
with, by amounts from millimetres to metres. One code change
removes the violations of dive-deco and Subsurface on the
grid, nearly all of OSTC4's on reference coefficients, and
those of hwOS's own simulated state. The errors are of
different kinds: a data entry (OSTC4's table), a planning
shortcut (dive-deco's single-compartment recomputation), a
rounding allowance (hwOS, Subsurface) and a decision taken
from a state that is then discarded (OSTC4's first stop).
None of them is visible in a single number such as the
maximum GF of a log, and two of them lie at points that
endpoint checks at stops do not see: the arrival at a
shallower depth before the next exposure (hwOS) and the
anchor crossing within an ascent (dive-deco).

Some differences are conventions rather than errors: the
4-min first compartment, the initial nitrogen fraction,
Subsurface's interpolation of tolerated pressure, and
whether the anchor may depend on the logging interval. They
change verdicts against a common reference and are reported
as such. Table 4 groups the nine aspects the audit raised by
the kind of evidence behind each: a defect confirmed by a
single change, an observation inside the planner, a
convention, or a limit of representation.

\hypertarget{a-conformance-test}{%
\subsection{A conformance test}\label{a-conformance-test}}

A planner's developers can run the test of Section 2.6 on
each commit. The test fixes the input set and the meaning of
a pass: every expected profile present, complete and
compliant, with a certain verdict. The audit shows why each
element is needed. Without the expected set, an empty or
truncated output would pass; and without the completion
flag, hwOS's unfinished plan would be scored as complete.

For closed-source computers only published outputs are
available, and they do not suffice. The same scorer converts
no-stop times into equivalent GFs: in Sayer et al.'s data
\cite{r8}, no constant GF reproduced any of the 43 models' 15
and 50 msw mean no-stop times, and every model's equivalent
GF was higher at 50 than at 15 msw; no constant GF
reproduced any of six published no-decompression-limit
series (Supplementary S6). A no-stop time does not identify
a setting or an implementation. Published schedules for a
fixed set of profiles, with the full pressure path and the
anchor, would let a third party run the same test on a
closed device.

\hypertarget{compliance-and-risk}{%
\subsection{Compliance and risk}\label{compliance-and-risk}}

The scorer answers whether a schedule keeps a stated model's
ceiling. The NEDU pair is consistent with this being a
different question from DCS risk: within one trial, the
schedule that sits further inside the ceiling by this
measure had more DCS. The two quantities are complementary.
A planner should keep the model it claims; whether the model
is safe is decided by human outcome data, which a certified
score cannot replace.

\hypertarget{limitations}{%
\subsection{Limitations}\label{limitations}}

\begin{itemize}
\tightlist
\item
  \textbf{Scope.} Air, a single gas, single dives at sea
  level, last stop 3 m.
\item
  \textbf{Pinned commits on a host.} Results concern the
  pinned commits run on a host computer; we make no claim
  about released firmware builds, devices or graphical
  programs.
\item
  \textbf{A grid, not a sample.} The 720 profiles are a
  fixed design; counts measure coverage of that design, not
  the frequency of violations in use.
\item
  \textbf{Drivers.} Each driver fixes how the planner is
  called and how often the bottom is logged; dive-deco's
  anchor and OSTC4's counts with the uncorrected table
  depend on this, and the conditions are reported.
\item
  \textbf{Comparison builds.} They show cause and effect on
  the grid and are not proposed fixes.
\item
  \textbf{Outcome data.} The human-trial comparison is a
  retrospective secondary analysis of five published
  schedules.
\end{itemize}

The findings were reported to the developers of all four
planners before submission.

\hypertarget{acknowledgements-and-declarations}{%
\section*{Acknowledgements and
declarations}\label{acknowledgements-and-declarations}}
\addcontentsline{toc}{section}{Acknowledgements and
declarations}

\textbf{Ethical approval:} not applicable (no human or
animal participants; published reports and open-source code
only). \textbf{Funding:} none. \textbf{Competing interests:}
none. \textbf{CRediT:} H. Fukui --- conceptualisation,
methodology, software, formal analysis, validation, writing.

\hypertarget{data-and-code-availability}{%
\section*{Data and code
availability}\label{data-and-code-availability}}
\addcontentsline{toc}{section}{Data and code availability}

The Lean 4 sources with the clean-build log and axiom audit,
the scorer, the drivers, observation and comparison builds
of the four planners, the conformance test, and all outputs
with a one-command reproduction are available at
https://github.com/hirokifukui/zhl16c-gf-verify and archived
at https://doi.org/10.5281/zenodo.24771510 (version 1.0.3).
The planners themselves are retrieved at the pinned commits
and are not redistributed.

\hypertarget{declaration-of-generative-ai-and-ai-assisted-technologies-in-the-manuscript-preparation}{%
\section*{Declaration of generative AI and AI-assisted
technologies in the manuscript
preparation}\label{declaration-of-generative-ai-and-ai-assisted-technologies-in-the-manuscript-preparation}}
\addcontentsline{toc}{section}{Declaration of generative AI
and AI-assisted technologies in the manuscript preparation}

During the preparation of this work the author used Claude
(Anthropic) to assist with drafting and editing the text,
and ChatGPT (OpenAI) for independent review of the
manuscript and code. After using these tools, the author
reviewed and edited the content as needed and takes full
responsibility for the content of the published article.

\clearpage

\hypertarget{tables}{%
\section*{Tables}\label{tables}}
\addcontentsline{toc}{section}{Tables}

\begin{landscape}
\footnotesize
\setlength{\tabcolsep}{3pt}
\begin{longtable}{>{\raggedright\arraybackslash}p{1.43cm}>{\raggedright\arraybackslash}p{1.50cm}>{\raggedright\arraybackslash}p{0.97cm}>{\raggedright\arraybackslash}p{4.04cm}>{\raggedright\arraybackslash}p{2.16cm}>{\raggedright\arraybackslash}p{1.12cm}>{\raggedright\arraybackslash}p{1.16cm}>{\raggedright\arraybackslash}p{3.99cm}>{\raggedright\arraybackslash}p{4.04cm}}
\multicolumn{9}{p{24cm}}{\normalsize\textbf{Table 1.} Planners audited. All were built from the pinned commit on a host computer; constants are the planner's own.}\\[4pt]
\toprule
\textbf{planner} & \textbf{commit} & \textbf{language} & \textbf{entry point driven} & \textbf{first compartment} & \textbf{water vapour (bar)} & \textbf{initial N₂ fraction} & \textbf{anchor rule} & \textbf{GF evaluated at} \\
\midrule
\endhead
dive-deco 6.1.2 & 7f70ce0 & Rust & library \texttt{plan} (bottom logged once or every 1 s) & 4 min (a 1.2599, b 0.5050) & 0.0627 & 0.79 & first depth where the ceiling becomes positive; never reset & current depth, truncated to a whole percent; GF\_high when not in deco \\
OSTC4 & 28d8ed2 (mirror) & C & \texttt{buehlmann\_calc\_deco} (tissues and planner every 1 s during the bottom; called once or every 10 s as sensitivity) & 5 min (1b) & 0.0493 & 0.7902 & first stop of the plan & depth of the next stop (stop loop); GF\_high within 0.5 m of the surface \\
hwOS & 794b0dc (mirror) & C & deco engine \texttt{p2\_deco.c}, invoked twice per second as in dive mode & 4 min (a 1.2599, b 0.5050) & 0.0627 & 0.7902 & raised whenever a deeper stop is found & current depth in whole metres; GF\_high within the no-stop limit \\
Subsurface & 22804ae & C++ & \texttt{plan()} in \texttt{core/planner.cpp} & 5 min (1b) & 0.0627 & 0.781 & deepest ceiling during the dive & current depth; tolerated pressure interpolated between anchor and surface \\
\bottomrule\end{longtable}
\end{landscape}

\begin{landscape}
\footnotesize
\setlength{\tabcolsep}{3pt}
\begin{longtable}{>{\raggedright\arraybackslash}p{2.60cm}>{\raggedright\arraybackslash}p{5.22cm}>{\raggedright\arraybackslash}p{2.91cm}>{\raggedleft\arraybackslash}p{1.49cm}>{\raggedleft\arraybackslash}p{1.49cm}>{\raggedleft\arraybackslash}p{1.49cm}>{\raggedright\arraybackslash}p{4.12cm}>{\raggedleft\arraybackslash}p{1.49cm}}
\multicolumn{8}{p{24cm}}{\normalsize\textbf{Table 2.} Violations of each planner against its own GF line on the 720-profile grid. Scored rows use the reference equations with the stated constants and the planner's own anchor; certain verdicts under interval arithmetic. Worst margin: least lower bound of GF line minus required GF.}\\[4pt]
\toprule
\textbf{planner} & \textbf{path scored} & \textbf{model condition} & \textbf{rows} & \textbf{violate} & \textbf{worst margin} & \textbf{comparison build} & \textbf{violate after} \\
\midrule
\endhead
dive-deco & driver output, bottom logged once & own constants & 720 & 24 & -0.0264 & D1: sloped GF for every compartment & 0 \\
dive-deco & driver output, bottom logged every 1 s & own constants & 720 & 372 & -0.1007 & D1 & 0 \\
OSTC4 & stop table, tissues and planner every 1 s & reference coefficients & 720 & 283 & -0.0322 & D3: four 10-s table entries & 2 \\
OSTC4 & stop table, tissues and planner every 1 s & own constants & 720 & 407 & -0.0423 & D3 & 225 \\
OSTC4 (sensitivity) & stop table, planner called once & reference coefficients & 720 & 283 & -0.0322 & D3 & 2 \\
OSTC4 (sensitivity) & stop table, planner called once & own constants & 720 & 407 & -0.0423 & D3 & 225 \\
OSTC4 (sensitivity) & stop table, tissues and planner every 10 s & reference coefficients & 720 & 2 & -0.0089 & D3 & 2 \\
OSTC4 (sensitivity) & stop table, tissues and planner every 10 s & own constants & 720 & 182 & -0.0190 & D3 & 225 \\
hwOS & displayed schedule & own constants & 719 & 90 & -0.0101 & exact round-up of the ceiling & 57 \\
hwOS & internal path & own constants & 719 & 179 & -0.0028 & exact round-up of the ceiling & 0 \\
Subsurface & plan samples & own constants & 720 & 64 & -0.0012 & unrounded final surfacing check & 0 \\
OSTC4 + D3 & ascent adopted by the planner (continuous paths) & own constants & 605 & 15 & -0.0142 & --- & --- \\
\bottomrule\end{longtable}
Planner's own state (no reference scoring): - hwOS 794b0dc, planner's own tissues and GF at every plan event: lines 719 (excl. 1 flagged 0x80), margin \textless{} 0 at some event 178 (arrival only 98), least margin -0.00283455849 - hwOS, ceiling round-up exact, planner's own tissues and GF at every plan event: lines 719 (excl. 1 flagged 0x80), margin \textless{} 0 at some event 0 (arrival only 0), least margin 9.65595245e-06 - Subsurface 22804ae, plan() state on reaching the surface: lines 720, surface GF above GF\_high 70, largest excess 0.001196748 - Subsurface, final surfacing unrounded, plan() state at the surface: lines 720, surface GF above GF\_high 0, largest excess -0.000042308 - Subsurface, planner initial 0.790, plan() state at the surface: lines 720, surface GF above GF\_high 56, largest excess 0.001455424
\end{landscape}

\begin{landscape}
\footnotesize
\setlength{\tabcolsep}{3pt}
\begin{longtable}{>{\raggedright\arraybackslash}p{5.82cm}>{\raggedleft\arraybackslash}p{1.40cm}>{\raggedleft\arraybackslash}p{1.40cm}>{\raggedleft\arraybackslash}p{3.04cm}>{\raggedright\arraybackslash}p{2.54cm}>{\raggedleft\arraybackslash}p{1.87cm}>{\raggedleft\arraybackslash}p{2.42cm}>{\raggedleft\arraybackslash}p{2.30cm}}
\multicolumn{8}{p{24cm}}{\normalsize\textbf{Table 3.} Size of the violations. Repaired: the greedily extended schedule passes the full compliance check. Ceiling distances at the least-margin point, tissue state fixed there: GF frozen at its value there, or following the GF line with depth.}\\[4pt]
\toprule
\textbf{series} & \textbf{violations} & \textbf{repaired} & \textbf{not repairable by extending existing stops} & \textbf{extra stop time, median / max (s)} & \textbf{max share of stop time} & \textbf{ceiling distance, GF frozen (m)} & \textbf{ceiling distance, GF line (m)} \\
\midrule
\endhead
dive-deco, bottom logged every 1 s & 372 & 310 & 62 & 103 / 1698 & 14.0\% & 2.298 & 2.298 \\
dive-deco, bottom logged once & 24 & 15 & 9 & 13 / 79 & 0.4\% & 0.602 & 1.014 \\
OSTC4, tissues and planner every 1 s, reference coefficients & 283 & 281 & 2 & 41 / 80 & 5.3\% & 0.333 & 0.385 \\
OSTC4, tissues and planner every 1 s, own constants & 407 & 396 & 11 & 58 / 278 & 12.4\% & 0.429 & 0.496 \\
OSTC4 + D3, adopted ascent & 15 & 11 & 4 & 1 / 2 & 0.019\% & 0.235 & 0.235 \\
hwOS, displayed (complete plans) & 90 & 90 & 0 & 57.5 / 309 & 1.3\% & 0.037 & 0.039 \\
Subsurface & 64 & 64 & 0 & 5 / 41 & 0.2\% & 0.004 & 0.004 \\
\bottomrule\end{longtable}
\end{landscape}

\begin{landscape}
\footnotesize
\setlength{\tabcolsep}{3pt}
\begin{longtable}{>{\raggedright\arraybackslash}p{5.18cm}>{\raggedright\arraybackslash}p{6.25cm}>{\raggedright\arraybackslash}p{11.37cm}}
\multicolumn{3}{p{24cm}}{\normalsize\textbf{Table 4.} Nine aspects raised by the audit, by the kind of evidence behind each.}\\[4pt]
\toprule
\textbf{aspect} & \textbf{planner} & \textbf{evidence} \\
\midrule
\endhead
coefficient table & OSTC4 (D3) & defect confirmed by a single change: four entries disagree with the table's formula; with tissues updated every second as in the firmware, the correction leaves 2 of 283 violations on the reference coefficients (225 of 407 on OSTC4's own constants); with 10-s tissue updates, which the firmware does not use, 2 and 2 \\
constants & all & convention: first compartment, water vapour, initial nitrogen; reported as sensitivities \\
partial recomputation & dive-deco (D1) & defect confirmed by a single change: only the leading compartment receives the sloped GF in planning mode \\
anchor & dive-deco, hwOS, Subsurface & convention: depends on logging granularity, ratchets with deeper stops, or follows the deepest ceiling \\
clock and path & hwOS & observation: the planner moves between stops without advancing time; the displayed schedule ascends at 10 m/min \\
rolled-back state & OSTC4 & observation inside the planner: the first stop is chosen from a discarded trial state and not checked on arrival \\
rounding & hwOS, Subsurface & defect confirmed by a single change: lenient conversion of the ceiling at surfacing \\
interpolation & Subsurface & convention: tolerated tissue pressure interpolated linearly; conservative, equal at both ends \\
truncation & hwOS & limit of representation: chained 99-min stop entries exhaust a plan-wide counter; the planner warns \\
\bottomrule\end{longtable}
\end{landscape}

\begin{landscape}
\footnotesize
\setlength{\tabcolsep}{3pt}
\begin{longtable}{>{\raggedright\arraybackslash}p{8.91cm}>{\raggedright\arraybackslash}p{10.54cm}>{\raggedleft\arraybackslash}p{3.35cm}}
\multicolumn{3}{p{24cm}}{\normalsize\textbf{Table 5.} Human trials: standardised air schedules, DCS outcomes and certified GF in the reference model (33 fsw = 1 atm).}\\[4pt]
\toprule
\textbf{schedule} & \textbf{DCS} & \textbf{certified GF} \\
\midrule
\endhead
NEDU TR 11-06 shallow (VVal-18) & 3/192 (cases/dives) & 0.9426--0.9427 \\
NEDU TR 11-06 deep (BVM(3)) & 10/198 (cases/dives; 10 after case review; 11/198 as first reported) & 0.7621--0.7622 \\
NEDU (Andrew \& Doolette 2020) VVal-79 132 fsw/20 & 0/96 (cases/dives) & 0.9956--0.9957 \\
DNC USN-Rev6 140/20 at 40 msw & 1/20 (treated/performed) & 1.0566--1.0567 \\
DNC USN-Rev6 + 3 min at 3 msw & 1/12 (treated/performed) & 0.9542--0.9543 \\
\bottomrule\end{longtable}
\end{landscape}

\hypertarget{figures}{%
\section*{Figures}\label{figures}}
\addcontentsline{toc}{section}{Figures}

\begin{figure}[!htbp]\centering\includegraphics[width=\textwidth,height=0.6\textheight,keepaspectratio]{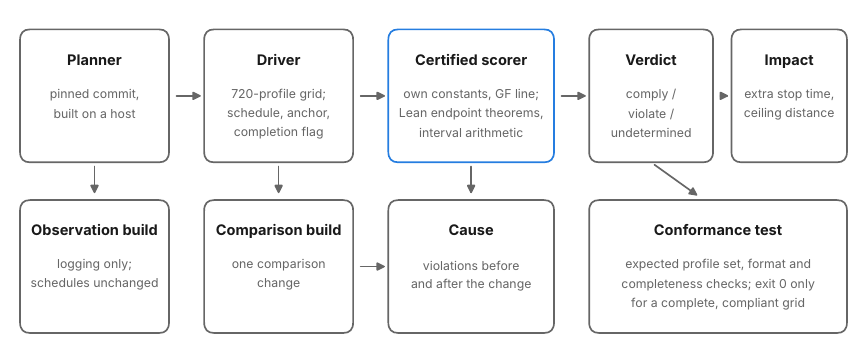}\caption{The audit. Each planner is built at a pinned commit and run by a driver on 720 air profiles; the driver prints the schedule, the planner's anchor and a completion flag. The scorer checks every schedule against the planner's own GF line and constants (OSTC4's stop tables also on the common reference coefficients), using the Lean-proved endpoint theorems and interval arithmetic, and returns comply, violate or undetermined; violations are converted into extra stop time and ceiling distance. Observation builds log the planner's internal state without changing its schedules; comparison builds make one change to test a cause. The conformance test packages the scorer with checks of the expected profile set, the format and completeness.}\end{figure}

\begin{figure}[!htbp]\centering\includegraphics[width=\textwidth,height=0.85\textheight,keepaspectratio]{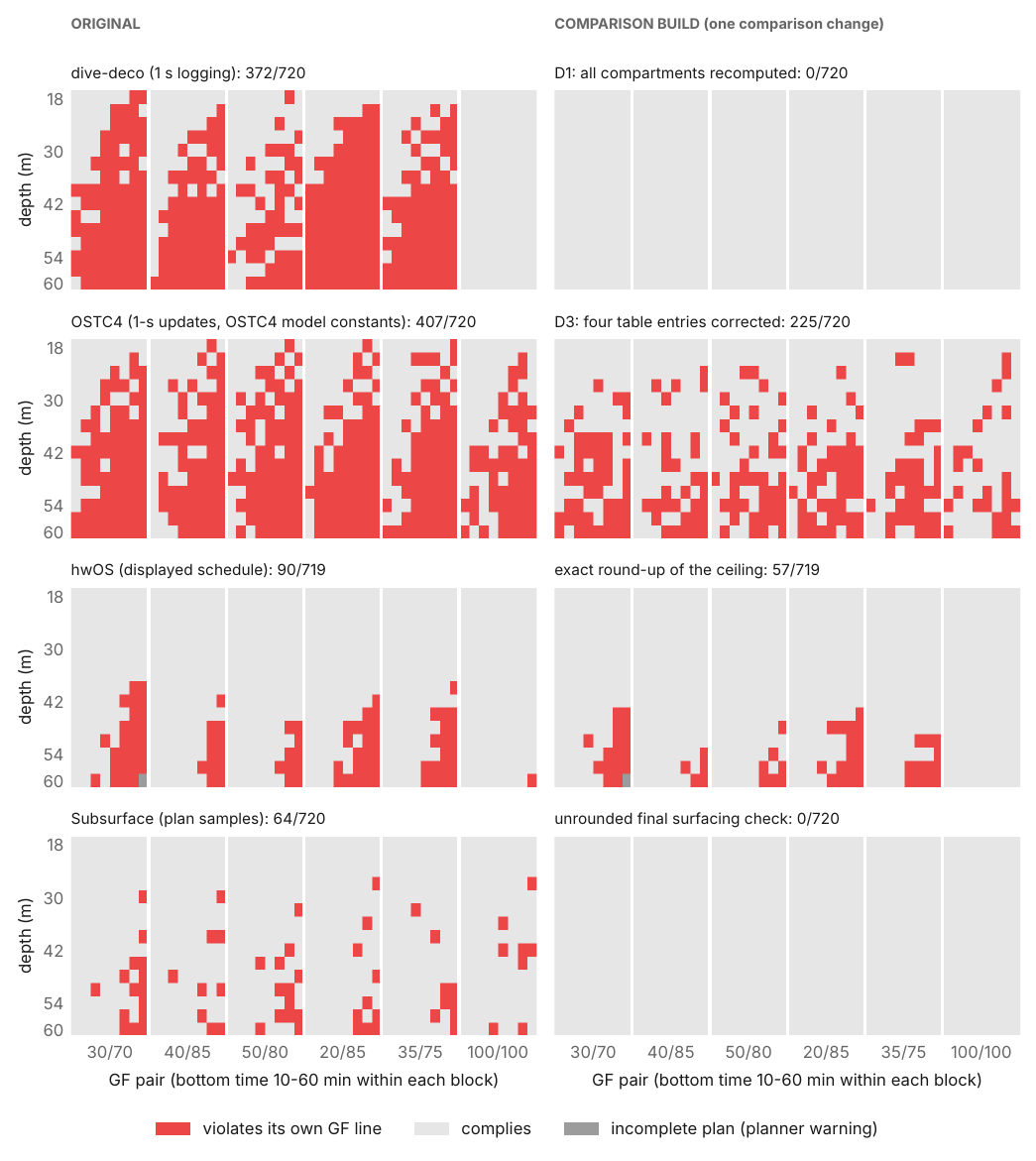}\caption{Violations on the grid. Each panel shows the 720 profiles: depth 18--60 m (rows) and, within each GF block, bottom times 10, 15, 20, 25, 30, 40, 50 and 60 min (columns). Red: the schedule violates the planner's own GF line; grey: it complies; dark grey: the planner flagged the plan as incomplete (not scored as complete). Left: original code; right: the comparison build that makes one change. dive-deco with the bottom logged every second (own constants); OSTC4 with tissues updated every second during the bottom, as the firmware does, and the planner called every second by the host (OSTC4 model constants; on the reference model constants the counts are 283 and 2, Table 2); hwOS as displayed (own constants); Subsurface plan samples (own constants).}\end{figure}

\begin{figure}[!htbp]\centering\includegraphics[width=\textwidth,height=0.6\textheight,keepaspectratio]{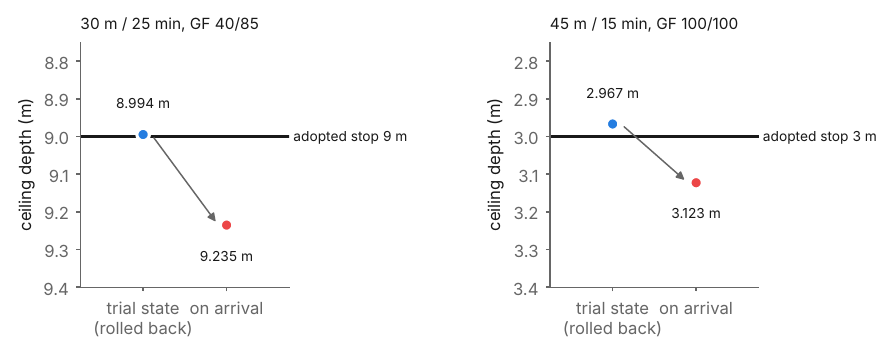}\caption{OSTC4's first-stop decision, observed inside the planner (D3-corrected build). Blue: ceiling in the state after a 3 m trial ascent that the planner rolls back; red: ceiling on arrival at the adopted stop (black line). The planner chooses the stop from the trial state and does not check the ceiling on arrival.}\end{figure}

\begin{figure}[!htbp]\centering\includegraphics[width=\textwidth,height=0.6\textheight,keepaspectratio]{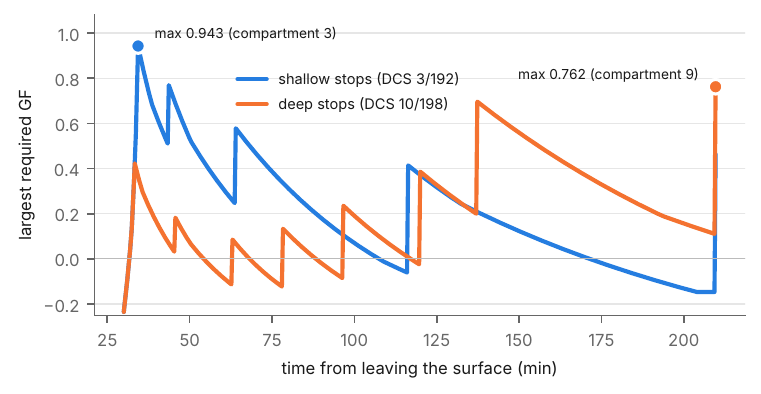}\caption{Largest required GF against time from leaving the surface, shown from the start of the ascent, for the two schedules of NEDU TR 11-06 (170 fsw, 30 min, 174 min total stop time in both; reference model, 33 fsw = 1 atm). Values below zero mean that every compartment is below ambient pressure. Dots mark the maximum, which is the certified GF of the schedule, with the binding compartment: arrival at the first stop for the shallow-stop schedule, surfacing for the deep-stop schedule. The schedule with the lower certified GF had more DCS.}\end{figure}


\begin{thebibliography}{99}
\bibitem{r1} P. Denoble, The validation of dive computer decompression
safety, Alert Diver (Q3 Summer 2010).
https://dan.org/alert-diver/article/the-validation-of-dive-computer-decompression-safety/
(accessed 25 November 2026).
\bibitem{r2} S.L. Blogg, M.A.~Lang, A. Møllerløkken (Eds.), Proceedings
of the Validation of Dive Computers Workshop, Gdansk,
Poland, 24 August 2011, Norwegian Labour Inspection
Authority, Trondheim, 2012.
\bibitem{r3} CEN, EN 13319:2000 Diving accessories --- Depth gauges and
combined depth and time measuring devices --- Functional and
safety requirements, test methods, 2000.
\bibitem{r4} D. Fraedrich, Validation of algorithms used in commercial
off-the-shelf dive computers, Diving Hyperb. Med. 48 (2018)
252--258. https://doi.org/10.28920/dhm48.4.252-258.
\bibitem{r5} A.A. Bühlmann, Decompression --- Decompression Sickness,
Springer, Berlin, 1984.
https://doi.org/10.1007/978-3-662-02409-6.
\bibitem{r6} A.A. Bühlmann, E.B. Völlm, P. Nussberger, Tauchmedizin, 5th
ed., Springer, Berlin, 2002.
\bibitem{r7} E.C. Baker, Understanding M-values, Immersed 3(3) (1998).
\bibitem{r8} M.D.J. Sayer, E. Azzopardi, A. Sieber, Decompression
management by 43 models of dive computer: single square-wave
exposures to between 15 and 50 metres' depth, Diving Hyperb.
Med. 44 (2014) 193--201.
\bibitem{r9} D. Cialoni, M. Pieri, C. Balestra, A. Marroni, Dive risk
factors, gas bubble formation, and decompression illness in
recreational SCUBA diving: analysis of DAN Europe DSL data
base, Front. Psychol. 8 (2017) 1587.
https://doi.org/10.3389/fpsyg.2017.01587.
\bibitem{r10} S. De Ridder, N. Pattyn, X. Neyt, P. Germonpré, Selecting
optimal air diving gradient factors for Belgian military
divers: more conservative settings are not necessarily
safer, Diving Hyperb. Med. 53 (2023) 251--258.
https://doi.org/10.28920/dhm53.3.251-258.
\bibitem{r11} V. Bajaj, K. Elmaaroufi, N. Fulton, A. Platzer, Verifiably
safe SCUBA diving using commodity sensors: work-in-progress,
in: Proc. International Conference on Embedded Software
Companion (EMSOFT 2019), ACM, 2019, pp.~1--2.
https://doi.org/10.1145/3349568.3351554.
\bibitem{r12} B. Marsh, The algorithmic geometry of decompression
schedules, arXiv:2510.17551v5, 2026.
\bibitem{r13} H.R. Schreiner, P.L. Kelley, A pragmatic view of
decompression, in: C.J. Lambertsen (Ed.), Underwater
Physiology IV, Academic Press, New York, 1971, pp.~205--219.
https://doi.org/10.1016/B978-0-12-434750-2.50030-7.
\bibitem{r14} L. de Moura, S. Ullrich, The Lean 4 theorem prover and
programming language, in: Automated Deduction --- CADE 28,
LNCS 12699, Springer, 2021, pp.~625--635.
https://doi.org/10.1007/978-3-030-79876-5\_37.
\bibitem{r15} The mathlib Community, The Lean mathematical library, in:
Proc. 9th ACM SIGPLAN International Conference on Certified
Programs and Proofs (CPP 2020), ACM, 2020, pp.~367--381.
https://doi.org/10.1145/3372885.3373824.
\bibitem{r16} R.E. Moore, R.B. Kearfott, M.J. Cloud, Introduction to
Interval Analysis, SIAM, Philadelphia, 2009.
\bibitem{r17} F. Johansson et al., mpmath: a Python library for
arbitrary-precision floating-point arithmetic.
https://mpmath.org.
\bibitem{r18} K. Groblewski, dive-deco (Rust library), version 6.1.2,
commit 7f70ce0, https://github.com/KG32/dive-deco (accessed
1 December 2026).
\bibitem{r19} heinrichs weikamp, OSTC4 firmware source, official
repository https://code.heinrichsweikamp.com/public (ostc4);
GitHub mirror https://github.com/mikeller/ostc4, commit
28d8ed2 (accessed 1 December 2026).
\bibitem{r20} heinrichs weikamp, hwOS firmware source, official repository
https://code.heinrichsweikamp.com/public (hwos\_code);
GitHub mirror https://github.com/mikeller/hwos\_code, commit
794b0dc (accessed 1 December 2026).
\bibitem{r21} Subsurface divelog, planner (core/planner.cpp,
core/deco.cpp), commit 22804ae,
https://github.com/subsurface/subsurface (accessed 1
December 2026).
\bibitem{r22} D.J. Doolette, W.A. Gerth, K.A. Gault, Redistribution of
decompression stop time from shallow to deep stops increases
incidence of decompression sickness in air decompression
dives, NEDU TR 11-06, Navy Experimental Diving Unit, Panama
City, FL, July 2011.
\bibitem{r23} B.T. Andrew, D.J. Doolette, Manned validation of a US Navy
Diving Manual, Revision 7, VVal-79 schedule for short bottom
time, deep air decompression diving, Diving Hyperb. Med. 50
(2020) 43--48. https://doi.org/10.28920/dhm50.1.43-48.
\end{thebibliography}
\end{document}